# Spin-Reorientation-Induced Topological Hall and Nernst Effects in a Kagome Magnet $Tb(Mn_{1-x}Cr_x)_6Sn_6$, $x \approx 0.4$

Olajumoke Oluwatobiloba Emmanuel[1#], Shuvankar Gupta[1#], Si Athena Chen[2], Tao Hong[2], Narendirakumar Narayanan[3,4], Thomas Heitmann[3,4,5], Pengpeng Zhang[1], and Xianglin Ke[1]

[1]Department of Physics and Astronomy, Michigan State University, East Lansing, Michigan 48824-2320, USA

[2]Neutron Scattering Division, Oak Ridge National Laboratory, Oak Ridge, Tennessee 37831, USA

[3]Missouri Research Reactor, University of Missouri, Missouri, Columbia 65211, USA

[4]Material Science and Engineering Institute, University of Missouri, Missouri Columbia 65201, USA

[5]Department of Physics and Astronomy, University of Missouri, Missouri, Columbia 65211, USA

#: These authors contributed equally to this work.

**Abstract:**

Materials with Kagome-lattice, which host Dirac bands, flat bands, and van Hove singularities, often exhibit unconventional transport phenomena when coupled to magnetic order. $TbMn_6Sn_6$ with a Kagome plane of Mn atoms is an excellent platform showcasing such property-geometry relationship. In this article, via magnetization, electronic and thermoelectric transport, as well as single-crystal neutron diffraction measurements, we show that Cr substitution on the Mn sites drastically alters magnetic and electronic properties in $Tb(Mn_{1-x}Cr_x)_6Sn_6$ with $x \approx 0.4$. Importantly, in contrast to the pristine compound, we find that this material exhibits an intermediate phase between two ferrimagnetic states with distinct in-plane and out-of-plane spin orientations. Near this intermediate phase region, the material hosts sizable topological Hall and topological Nernst effects, which are presumably ascribable to non-zero scalar spin chirality driven by the enhanced transverse spin fluctuations or the complex domain walls formed during the spin reorientation process.

## I. Introduction

Layered Kagome-lattice materials have emerged as a fertile platform for exploring the interplay between band topology, magnetism, and strong electronic correlations [1–3]. In these systems, the Kagome lattice leads to Dirac cones, flat bands, and Berry-curvature hotspots arising from massive Dirac or Weyl points [4–13]. These momentum-space band-structure features give rise to striking magnetoelectric phenomena such as large intrinsic anomalous Hall effects (AHEs) and chiral anomalies [12,14–20]. In addition to momentum-space Berry curvature, Kagome metals can also host real-space Berry phases arising from Skyrmion lattices or from other non-coplanar spin textures with a finite scalar spin chirality, $\chi = \mathbf{S}_i \cdot (\mathbf{S}_j \times \mathbf{S}_k)$ [21–23], which leads to topological Hall effect (THE) [24–29].

Recent studies on isostructural $RMn_6Sn_6$ compounds including $YMn_6Sn_6$ [27,30], $ErMn_6Sn_6$ [28,29], and $ScMn_6Sn_6$ [24,25] have shown that these compounds host non-coplanar spin configurations and/or chiral spin fluctuations, which yield finite scalar spin chirality and lead to sizable topological Hall Effect (THE) and topological Nernst effect (TNE). In these materials, the incommensurate spiral magnetic phases at zero field and the field-induced transverse conical spin (TCS) structures are essential for the generation of non-zero spin chirality. In contrast, $TbMn_6Sn_6$, a ferrimagnet with *c*-axis magnetic moment, exhibits large intrinsic AHE and anomalous Nernst effect (ANE) associated with Berry curvature of gapped Dirac points [12,31–33]. Interestingly, a recent study reported a finite THE in $TbMn_6Sn_6$ near the spin-reorientation phase transition when the magnetic field is applied within the *ab*-plane, which was attributed to the formation of Skyrmion-like magnetic textures [34] .

Chemical substitution on the rare-earth/transition-metal sites such as in $TbMn_{6-x}Ti_xSn_6$ [35], $TbMn_{6-x}Al_xSn_6$ [36], $Tb_{1-x}Mg_xMn_6Sn_6$ [37],$Tb_{1-x}Gd_xMn_6Sn_6$ [38] and $Tb(Mn_{1-x}Cr_x)_6Sn_6$ [39–41] has been shown to alter magnetic and electronic properties. Of particular interest is $Tb(Mn_{1-x}Cr_x)Sn_6$ in which Cr acts as a hole dopant to shift the Fermi level relative to Berry-curvature hotspots. Indeed, first-principles calculations show that hole doping in $RMn_6Sn_6$ can strongly enhance the intrinsic anomalous Hall conductivity by accessing multiple anti-crossing features in the band structure [11,33,39,42,43]. In addition, the Cr substitution can modify both intralayer and interlayer exchange interactions, which can consequently tip the energetic balance between different interactions including magnetic anisotropy, Heisenberg exchange, and Zeeman interactions. For instance, Cr substitution to Mn Kagome sites was found to suppress both ferrimagnetic transition and spin reorientation transition temperatures, in addition to creating an intermediate region in which the magnetic moment rotates smoothly between the basal *ab* plane and the *c*-axis [40]. Above the spin reorientation transition temperature, a plateau-like THE was observed in $TbMn_4Cr_2Sn_6$, which was attributed to the evolution of two distinct magnetic domains due to the pre-assumed two different magnetic Kagome layers: one with fully occupied Mn atoms and the other with partially occupied Mn/Cr atoms [41]. Nevertheless, it is more natural to think of random Mn/Cr distribution within the Kagome layers, as revealed by the neutron diffraction measurements [40].

In this work, we report an observation of both THE and TNE in a Cr-substituted compound, $TbMn_{3.6(1)}Cr_{2.4(1)}Sn_6$ (i.e., $Tb(Mn_{1-x}Cr_x)_6Sn_6$ with $x \approx 0.4$) and discuss the correlation of these phenomena with its complex magnetic phase diagram. Magnetization measurements reveal that Cr substitution suppresses both the ferrimagnetic ordering temperature ($T_c$ ~ 230 K) and spin-reorientation temperature ($T_{sr}$ ~ 180 K) and introduces an intermediate phase between $T_{sr}$ and $T_l$ (~ 160 K). Single-crystal neutron diffraction reveals that in this intermediate temperature regime the ferrimagnetic structure of this compound exhibits both in-plane and out-of-plane components, which results from the delicate competition between distinct magnetic anisotropies of Tb and Mn spins and their exchange interactions. Furthermore, near this intermediate phase regime we find that this material shows sizable topological Hall and topological Nernst effects, which are presumably ascribable to the non-zero scalar spin chirality due to the enhanced transverse spin fluctuations or to the formation of magnetic domain walls during the spin reorientation process.

## II. Methods

Single crystals of $TbMn_{3.6(1)}Cr_{2.4(1)}Sn_6$ were grown using a Sn self-flux method, following procedures similar to those previously reported for the parent compound $TbMn_6Sn_6$ [12,33,39,44] . The elemental composition of the resulting crystals was confirmed by energy-dispersive X-ray spectroscopy (EDX) using a JEOL 7500F field-emission scanning electron microscope operating at 20 kV. EDX quantitative analyses are provided in the Supplementary Materials Table S1 [45]. Magnetization measurements were performed using the VSM-Superconducting Quantum Interference Device (SQUID) magnetometer. Samples were mounted using GE varnish and the measurements were conducted for both out-of-plane ($H \parallel c$) and in-plane field ($H \parallel ab$) orientations.

Electrical transport measurements, including longitudinal resistivity and Hall effect, were carried out using a Physical Property Measurement System (PPMS, Quantum Design). Thermoelectric measurements were performed using a custom-designed PPMS-compatible sample puck. Temperature gradients were monitored using calibrated type-E (Chromel–Constantan) thermocouples, while the thermoelectric voltage was measured with a Keithley 2182A nanovoltmeter. The cold end of the sample was anchored to an oxygen-free high-conductivity (OFHC) copper block using silver epoxy, ensuring efficient thermal sinking. A resistive heater (~ 1 kΩ) was attached to the hot end to generate a controlled in-plane heat current ($J_Q \parallel xy$–plane). All thermal transport measurements were performed with the magnetic field applied along the *z*-axis (out-of-plane). Note that the *c*-axis is along the *z*-direction, *a*-axis along the *x*-direction, and *y*-axis being orthogonal to *x*-axis in the *ab*-plane.

To examine the temperature- and magnetic field-dependent magnetic phases, single crystal neutron diffraction measurements were performed at the HB-2C Wide-Angle Neutron Diffractometer ($WAND^2$) at the High Flux Isotope Reactor (HFIR), Oak Ridge National Laboratory (ORNL). The data was collected using a monochromatic beam at 1.486 Å and a *Q*-range of 0.9 – 6.8 $Å^{-1}$ (d-spacing 0.9 -6.9 Å). Single crystal maps were collected at 1.5 K, 165 K, 175 K, and 300 K under magnetic fields of 0 T, 0.7 T, and 1.2 T. The data were reduced in MantidWorkbench [46] and refined using FullProf [47] suite to resolve the nuclear and magnetic structures. In addition, ordering parameters of several magnetic and nuclear peaks were measured over a wide temperature range. Note that since the magnetic and transport properties of Cr-doped $Tb(Mn_{1-x}Cr_x)_6Sn_6$ are highly sensitive to the Cr concentration [39], all the measurements, including magnetic, electrical, thermoelectric, and neutron scattering measurements, were done on the same piece of single crystal sample.

## III. Results and Discussion

The parent compound $TbMn_6Sn_6$ belongs to the broader $RMn_6Sn_6$ family (R = rare earth Y, Sc and Lu), in which the Mn atoms form a double-layer Kagome lattice. Within each Kagome plane, the Mn spins are ferromagnetically aligned, while the interlayer coupling depends sensitively on the choice of the rare-earth element [42,44]. In $TbMn_6Sn_6$, the magnetic orders emerge from the competing anisotropies and exchange interactions between the Mn-3*d* and Tb-4*f* sublattices. It becomes ferrimagnetically ordered with a Curie temperature $T_c \approx 423$ K, below which spins are parallel aligned within individual Tb and Mn sublattices but antiparallel aligned between Tb and Mn, and the spins orientate within the *ab* plane. This is followed by a spin-reorientation transition at $T_{sr} \approx 309$ K, where the spin orientation changes from in-plane to an out-of-plane configuration [12,13,48] .

To investigate the effect of Cr substitution on Mn Kagome sites, we performed temperature-dependent magnetization $M(T)$ measurements with fields applied along both the *c*-axis and *ab*-plane. Figures 1(a) and 1(b) present the zero-field-cooled (ZFC) and field-cooled warming (FCW) curves measured with an applied field of 0.01 T. For both magnetic field orientations, three anomalies are clearly observed: (i) a kink near $T_c \approx 230$ K, signaling the transition from the paramagnetic to ferrimagnetic state; and (ii) a second anomaly near $T_{sr} \approx 180$ K, corresponding to the onset of spin-reorientation transition where Tb and Mn spins start to rotate from an in-plane to an out-of-plane ferrimagnetic arrangement; (iii) a third anomaly $T_l \approx 160$ K signifies a complete spin reorientation. Between $T_l$ and $T_{sr}$ an intermediate ferrimagnetic phase appears with both in-plane and out-of-plane spin components, a feature absent in the pristine $TbMn_6Sn_6$ compound. Our temperature-dependent neutron diffraction measurements, as to be discussed later, further confirm the reorientation of Tb and Mn/Cr moments in the doped system. Note that in Figure 1(a) the FC and ZFC susceptibility curves exhibit a pronounced bifurcation below 150 K, which is presumably ascribable to the formation of magnetic domains during ZFC process or the enhanced magnetic fluctuations in this temperature regime as reported in the pristine compound [49].

Figure 1(c,d) show the isothermal magnetization curves $M(H)$ measured at various temperatures with the magnetic field applied along $H \parallel c$ and $H \parallel ab$, respectively. At $T = 50$ K, when the field is applied along the $c$-axis, the system exhibits a pronounced hysteresis loop with a finite coercive field and remanent magnetization, whereas for $H \parallel ab$ (Fig. 1(d)) the magnetization displays an almost linear field dependence up to 5 T. This strong directional contrast reflects the enhanced magnetic anisotropy at low temperature with strong uniaxial magnetocrystalline anisotropy inherent to $Tb^{3+}$ ions [50]. At higher temperatures (i.e., $T > T_l$), the isothermal magnetization measured with $H \parallel ab$ exhibits soft magnetic behavior, characterized by rapid saturation at a small field. In contrast, for $H||c$, the system shows a distinct feature with a field-induced metamagnetic-like phase transition.

The temperature dependence of resistivity ($\rho_{xx}$) and longitudinal Seebeck coefficient ($S_{xx}$) is presented in Figure 2(a). Both quantities exhibit anomalies upon approaching $T_l$: $\rho_{xx}(T)$ shows a kink at $T_l$, as highlighted by the derivative $d\rho_{xx}/dT$ plotted in the inset, while $S_{xx}(T)$ shows a pronounced dip around $T_l$. These features demonstrate the strong coupling between charge transport and spin structure. We next present the field dependence of longitudinal magnetoresistance (MR), particularly near the intermediate magnetic phase regime, as shown in Figures 2(c) and 2(d). The MR is defined as $\mathrm{MR}(\%) = \frac{\rho(H)-\rho(0)}{\rho(0)} * 100\%$, where $\rho(H)$ and $\rho(0)$ denote the resistivity measured with and without magnetic field, respectively. The magnetic field was applied along the $z$-axis, while the electrical current was applied within the $ab$-plane. At $T_l < T < 195$ K (near the intermediate phase regime), the MR curves form a dome shape feature with the MR magnitude increasing sharply at the field where the metamagnetic transition occurs, as shown in the isothermal $M(H)$ signatures in Fig. 1(d). In contrast, below $T_l$ where the system becomes ferrimagnetic with an out-of-plane easy axis, the system exhibits the typical “butterfly-shaped” MR loop, as presented in Fig. S1 [45]. These features underscore spin scattering in governing the MR response in this system.

We now turn to the transverse electronic and thermoelectric transport properties of $TbMn_{3.6(1)}Cr_{2.4(1)}Sn_6$. Figure 3(a) displays the electric Hall resistivity $\rho_{yx}$ as a function of magnetic field applied along the *z*(*c*)-axis, with electrical current applied along the *x*-axis and transverse voltage measured along the *y*-axis. In magnetic topological systems, the total Hall resistivity can be expressed as $\rho_{yx} = \rho_{yx}^N + \rho_{yx}^A + \rho_{yx}^T$, where $\rho_{yx}^N$, $\rho_{yx}^A$, and $\rho_{yx}^T$ represent the normal, anomalous, and topological Hall contributions, respectively. The normal Hall term is defined as $\rho_{yx}^N = R_0H$, where the sign of $R_0$ determines the dominant carrier type [51]. The anomalous Hall term $\rho_{yx}^A = R_S4\pi M$, where $M$ and $R_S$ stand for magnetization and anomalous Hall coefficient respectively, originates from the intrinsic Berry curvature of the electronic band structure or extrinsic contributions from side jump / skew scattering [51]. A detailed analysis to disentangle the intrinsic and extrinsic contribution to the anomalous Hall component is presented in Fig. S3 [45], which includes Ref [52]. The topological term $\rho_{yx}^T$ arises from the Berry curvature associated with non-zero scalar spin chirality [53,54]. In the high-field region (3T - 5 T) where the topological contribution vanishes, $\rho_{yx}$ reduces to $\rho_{yx} = R_0H + R_S4\pi M$, allowing $R_0$ and $R_S$ to be extracted from linear fits of $\rho_{yx}/M$ versus $H/M$. Using this procedure, we determined the individual components $\rho_{yx}^N$, $\rho_{yx}^A$, and $\rho_{yx}^T$ at representative temperatures. Figure 3(b) shows an example of extracting various Hall components measured at 180 K, and Figure 3(c) presents the field-dependent topological Hall resistivity $\rho_{yx}^T$ extracted at several temperatures. Note we also used an alternative procedure reported in Ref. [27], in which the normal Hall contribution is allowed to evolve smoothly through the intermediate magnetic-field region, as shown in Figure S4, to extract the topological Hall component, which yields similar results.

A false-color map of $\rho_{yx}^{T}$ as a function of magnetic field and temperature is shown in Fig. 3(d). A couple of key features are worth pointing out. First, $\rho_{yx}^{T}$ exhibits a pronounced maximum of 1.60 $\mu\Omega$ cm around 180 K, comparable in magnitude to values reported in $YMn_6Sn_6$ and $ErMn_6Sn_6$ [27–30]. Second, the THE is confined within a narrow temperature window of 165–200 K and magnetic fields between 1.0 and 2.0 T, which is directly associated with the field-induced metamagnetic phase transitions seen in the isothermal magnetization measurements presented in Fig. 1(d). Importantly, this temperature region lies nearly at $T_l < T < T_{\mathrm{sr}}$, where the spin state is strongly influenced by the competition between Zeeman interactions, the in-plane magnetic anisotropy of Mn ions, and the out-of-plane magnetic anisotropy of Tb ions.

Figure 4(a) presents the transverse thermoelectric response measured near the intermediate magnetic phase region with the heat current applied along the $x$-axis, magnetic field along the $z$-axis, and the transverse thermo-voltage measured along the $y$-axis. Note that Ref. [41] only presented studies of electric Hall effects but not thermoelectric effects on a sister compound $TbMn_4Cr_2Sn_6$. The field-dependent Nernst effect coefficient $S_{\mathrm{yx}}$ features closely mirror the behavior of the electric Hall resistivity $\rho_{\mathrm{yx}}$ shown in Fig. 3(a). The temperature dependence of antisymmetrized $S_{yx}(T)$ together with the Hall resistivity $\rho_{yx}(T)$ measured at 5 T are plotted in Fig. 2(b). Both $S_{yx}(T)$ and $\rho_{yx}(T)$ exhibit a non-monotonic temperature dependence, with the maximum amplitude occurring near $T_{\mathrm{sr}}$, again suggesting that both transverse thermoelectric and electronic responses are closely correlated with the spin structure which consequently affects the electronic structure. The small anomaly observed in $S_{yx}(T)$ near 130 K is presumably associated with experimental noise in the measurement rather than an intrinsic feature of the sample. $S_{yx}$ and the Hall conductivity $\sigma_{yx}$ ( $\sigma_{yx} = \frac{-\rho_{yx}}{\rho_{xx}\rho_{xx}}$ ) are related via the Mott relation [55] $S_{yx} =$ $-\frac{\pi^2 k_B^2 T}{3e\,\sigma_{xx}}\frac{d\sigma_{yx}}{dE}\,|_{E_F}$, implying that Nernst signal depends on the energy derivative of the Hall conductivity near the Fermi level ($E_F$). The opposite sign of $S_{yx}$ and $\rho_{yx}$ may arise because the Hall effect reflects the cumulative Berry curvature of occupied states while the Nernst effect acts as a Fermi-surface probe, responding primarily to how Berry curvature evolves near the Fermi energy. These correspondences imply that both Hall and Nernst responses arise from the same underlying mechanisms, including both Berry curvature–driven anomalous transverse transport and spin chirality-induced topological contributions. Note that the maximum Nernst coefficient $S_{yx}$ magnitude is about 2.3 μV $K^{-1}$, which is comparable to that reported in related $RMn_6Sn_6$ compounds: ~2.2 μV $K^{-1}$ in $TbMn_6Sn_6$ [32], ~2.0 μV $K^{-1}$ in $YMn_6Sn_6$ [56], 2.21 μV $K^{-1}$ in $ScMn_6Sn_6$ [25], and ~2.1 μV $K^{-1}$ in $ErMn_6Sn_6$ [29].

Similar to the electrical Hall effect, the total Nernst signal can be expressed as $S_{yx} = S_{yx}^0 + S_{yx}^A + S_{yx}^T$, where $S_{yx}^0$, $S_{yx}^A$, and $S_{yx}^T$ represent the normal, anomalous, and topological Nernst contributions, respectively. Using the same fitting procedure employed for the Hall resistivity analysis described above, we can extract these three Nernst effect components. Figure 4(b) presents a representative procedure for the data measured at 180 K, while Figure 4(c) summarizes the extracted topological Nernst effect (TNE) at different temperatures. The corresponding contour map shown in Figure 4(d) reveals a sizeable TNE confined within a similar temperature–field phase region. This correspondence supports a common chirality-related origin for the two topological transverse responses.

In magnetic metals, the THE and TNE responses are commonly associated with an emergent magnetic field generated by a finite scalar spin chirality (SSC), $\chi = S_i \cdot (S_j \times S_k)$. Such chirality usually arises from static noncoplanar spin textures, including Skyrmion lattices, transverse conical states, or field-distorted spiral structures [27,28,30,57–59] . For instance, in $YMn_6Sn_6$, the THE was initially attributed to magnetic-field-induced transverse conical spiral (TCS) spin structure, producing finite scalar spin chirality [30] . Nevertheless, it was shown that, instead of the static TCS spin structure, the THE involves spin fluctuations within this TCS phase in which a topological chiral field was generated by the field-induced preferential chirality of magnetic excitations [27].

To understand the origin of the observed THE and TNE in $TbMn_{3.6(1)}Cr_{2.4(1)}Sn_6$, we performed single-crystal neutron diffraction measurements to determine the magnetic structures under both zero-field and applied magnetic-field conditions (Fig. S5 – Fig.S8). Figure 5(a) shows the temperature dependence of the integrated neutron diffraction intensities of (0 0 1), (1 0 0), and (1 0 1) Bragg reflections measured at zero field. Three distinct temperature regions can be identified, which are consistent with the phase regions identified in magnetic susceptibility measurements shown in Figure 1: (i) the low-temperature ferrimagnetic ground state at $T < T_l$, (ii) an intermediate regime at $T_l < T < T_{sr}$, and (iii) the high-temperature magnetically ordered phase at $T_{\mathrm{sr}} < T < T_{\mathrm{c}}$ . Because neutron scattering probes the component of the ordered magnetic moment perpendicular to the scattering vector $\mathbf{Q}$, the evolution of these reflections directly reflects changes in spin orientation. In the low-temperature region ($T < T_l$), the (0 0 1) reflection exhibits a pronounced suppression of scattering intensity upon cooling, becoming nearly zero below $\sim 165$ K (i.e., $T_l$). Concomitantly, the (1 0 0) and (1 0 1) reflections exhibit enhanced magnetic intensity at low temperatures. These features indicate a complete reorientation of the Mn and Tb moments, with the ordered moments aligned along the crystallographic $c$-axis**.** This is affirmed by the refined magnetic configuration based on Bragg peaks collected at 1.5 K (Fig.S5d) [45], as illustrated in Fig. 5(b), which reveals a collinear ferrimagnetic structure consisting of antiparallel

Mn and Tb moments aligned along the $c$-axis. Again, this microscopic picture directly corroborates the isothermal magnetization data [Fig. 1(c,d)], where $M$ saturates rapidly with $H \parallel c$ in contrast to nearly linear $M(H)$ feature for $H \parallel ab$, reflecting strong uniaxial anisotropy.

Upon warming up to the intermediate temperature range between $T_l$ and $T_{\mathrm{sr}}$, a pronounced redistribution of magnetic intensity is observed. The intensity of (0 0 1) Bragg reflection increases sharply, signaling a tilting of the ordered moments away from the $c$-axis. Simultaneously, the (1 0 0) and (1 0 1) magnetic intensities decrease. This complementary behavior unambiguously identifies the onset of a spin-reorientation transition in this temperature range. The zero-field neutron refinement provides direct insight into the spin configuration within the spin-reorientation regime. For instance, the refined spin structure at 165 K is presented in Fig. 5(b), which shows that both Tb and Mn moments exhibit both in-plane and out-of-plane components while keeping nearly collinear ferrimagnetic structure due to the strong antiferromagnetic coupling between Mn and Tb moments [45] . Such a slightly canted ferrimagnetic structure may be associated with the Cr substitution into Mn sites. We would like to point out that in a similar compound $TbCr_6Ge_6$, an early neutron powder diffraction study revealed a canted ferrimagnetic ordering with Tb and Cr spins not exactly antiparallel aligned [60]. Note that this tilting magnetic phase exists only within the narrow intermediate temperature window $T_l < T < T_{sr}$ , where competing magnetic anisotropies of Tb and Mn ions drive the spin-reorientation process. At $T_{sr}$, an additional anomaly marks the completion of the spin reorientation from the low-temperature out-of-plane ferrimagnetic ground state to the high-temperature in-plane ferrimagnetic configuration. Interestingly, neutron diffraction measurements conducted at a magnetic field of 0.7 T and 1.2 T applied along the $c$-axis at 175 K, where prominent THE and TNE are observed, show no additional magnetic reflections emerging within the instrumental Q (momentum transfer) resolution, as shown in Fig. S7 and Fig. S8 [45]. Instead, an increase in neutron diffraction intensities of (1 0 0) Bragg reflection is observed (Fig. S8), indicating more magnetic moment component titling toward the *c*-axis due to the Zeeman interaction. These results imply the absence of static noncoplanar magnetic structure in the presence (or absence) of magnetic field, such as static Skyrmion lattice, multi-q spin texture, or long-range noncoplanar spiral state, and thus making them unfavorable driving force for the observation of THE/TNE near this intermediate temperature regime. Note that a finite topological Hall signal was also reported in the parent compound $TbMn_6Sn_6$ for the field applied within the *ab*-plane at a small temperature region right above the spin reorientation transition, which was attributed to the formation of Skyrmion lattice [34]. However, very recent small angle neutron scattering studies found no evidence of a long-range ordered Skyrmion lattice, that is, no six-fold Bragg pattern was observed [61].

An intriguing question arises: how do the THE and TNE emerge in a system with static predominately collinear spin structure? As mentioned previously, it was recently proposed that spin fluctuations in the magnetic field-induced noncollinear TCS phase drive the topological Hall effect that was only observed in the TCS phase in the pristine $ErMn_6Sn_6$ and $YMn_6Sn_6$. Within the TCS phase, the non-zero SSC can be induced if transverse spin fluctuations of only one neighboring site (along the *y*-axis) are considered [27,28]. Similar mechanism was also proposed to correlate with the topological Hall effect in $Fe_3Ga_4$ [62]. However, in $TbMn_{3.6(1)}Cr_{2.4(1)}Sn_6$ as discussed above, no incommensurate (spiral) spin or noncoplanar spin structure is revealed in the neutron diffraction measurements in both absence and presence of magnetic fields; therefore, it seems counterintuitive that topological magnetic field can be induced even considering the spin fluctuations in the nearly collinear ferrimagnetic phase to account for the THE and TNE presented in Figure 3 and Figure 4. Recently, it was predicted that in collinear Kagome and honeycomb ferromagnets and collinear Kagome antiferromagnets, the Dzyaloshinskii–Moriya interaction (DMI), which break the effective time-reversal symmetry of the magnetic Hamiltonian, can induce finite SSC in magnetic excitations with a magnitude comparable to that observed in conventional non-coplanar spin systems, through which the conduction electrons can experience a topological field and lead to an emergence of THE [63,64]. Such a mechanism extends the conventional understanding that a finite SSC requires a static non-coplanar spin texture. Nevertheless, it alone cannot naturally explain why the THE/TNE in $TbMn_{3.6(1)}Cr_{2.4(1)}Sn_6$ are confined to a well-defined temperature–field phase region, i.e., near the intermediate temperature regime with a field-induced metamagnetic response, but not below $T_l$.

Therefore, it is reasonable to speculate that the observed THE/TNE in $TbMn_{3.6(1)}Cr_{2.4(1)}Sn_6$ is directly associated with spin reorientation. As discussed previously, at the intermediate temperature regime $T_l < T < T_{\mathrm{sr}}$, the spin reorientation transition arises from the competition of magnetic anisotropies of Mn and Tb ions with Tb favoring an out-of-plane anisotropy and Mn favoring an easy-plane anisotropy. As a result, near this intermediate phase, the net magnetic anisotropy energy landscape becomes much flatter, which makes spins of this system susceptible to transverse fluctuations. In this case, the local SSC can be expressed as $\chi = \mathbf{S}_{\mathrm{i}} \cdot (\delta\mathbf{S}_{\mathrm{j}} \times \delta\mathbf{S}_{\mathrm{k}})$, where $\delta\mathbf{S}_{\mathrm{j}}$ and $\delta\mathbf{S}_{\mathrm{k}}$ refer to the transverse spin fluctuations that are not parallel to each other. The application of magnetic field and/or the DMI intrinsic to the Kagome lattice [63] can break the degeneracy between clockwise and counterclockwise transverse spin fluctuations, leading to a non-zero net SSC that gives rise to the observation of THE/TNE. Importantly, within the intermediate phase region at $T_l < T < T_{\mathrm{sr}}$ with both in-plane and out-of-plane magnetic moment components, the transverse spin fluctuations are stronger, resulting in larger SSC and thus larger magnitude of THE/TNE, which is consistent with our experimental observations shown in Figure 3(d) and Figure 4(d). It is worth noting that the transverse spin fluctuations were not discussed in Ref. [41] as a potential mechanism for the observed THE in a sister compound $TbMn_4Cr_2Sn_6$. An alternative scenario for the observed THE in $TbMn_{3.6(1)}Cr_{2.4(1)}Sn_6$ may involve the formation of magnetic domains resulting from both temperature- and magnetic field-driven spin reorientations. Near the intermediate phase the magnetic configuration can be quite complex and susceptible to magnetic field due to the Zeeman interaction, as evidenced by the field-induced metamagnetic-like transitions shown in Figure 1(c). During the spin reorientation process, different magnetic domains may coexist, leading to complex spin textures within the domain walls. The applied magnetic field and DMI may prefer a chirality of the spin textures compared to the opposite chirality within the domain walls, which can give rise to non-zero net SSC [63,65,66]. Note that the formation of magnetic domains and their evolution with magnetic field were recently studied on a closely related compound $TbMn_4Cr_2Sn_6$ using magnetic force microscopy [41] and on $HoMn_6Sn_6$ using Lorentz transmission electron microscopy (LTEM) [67], in both of which the THE was reported. Interestingly, both 180° and 360° domain walls with non-collinear spin textures in $HoMn_6Sn_6$ were inferred based on the LTEM results [67]. Alternatively transverse spin fluctuations associated with the spins within the domain walls may favor one chirality as well in the presence of an external field, which leads to non-zero SSC. In contrast, at $T << T_l$ and $T >> T_{sr}$, the Tb’s uniaxial anisotropy and Mn’s in-plane anisotropy dominates, respectively, hence, either the domain wall width is too narrow or domain wall density is too low to induce the THE/TNE. Therefore, while the truly underlying mechanism accounting for the observed THE/TNE remains elusive, it is worth emphasizing that the temperature- and field-driven spin reorientation due to the competition of distinct magnetic anisotropies and Zeeman interaction plays an essential role for the emergence of THE. This may be a generic scenario and can be generally applied to account for the THE reported in other collinear ferrimagnets / ferromagnets, such as $TbMn_6Sn_6$ [34], $HoMn_6Sn_6$ [67], $Fe_3Ge$ [20, 68], and $TbMn_4Cr_2Sn_6$ [41] .

## III. Conclusion

In summary, our combined neutron diffraction, magnetization, electrical transport, and thermoelectric transport measurements demonstrate that Cr substitution on the Mn Kagome sites provides an effective route to reshape the magnetic and topological transport landscape in $TbMn_{3.6(1)}Cr_{2.4(1)}Sn_6$. The introduction of Cr stabilizes an intermediate magnetic phase absent in the parent compound, within which spins gradually reorientate from the in-plane direction to the out-of-plane direction due to the delicate competition of distinct magnetic anisotropies of Tb and Mn ions. Near this intermediate phase region, sizable field-induced topological Hall and topological Nernst responses emerge, which may be ascribable to nonzero scalar spin chirality due to the enhanced transverse spin fluctuations or to the formation of complex magnetic domain walls during the spin-reorientation process.

## Acknowledgement

S. G. and X.K. acknowledge financial support from National Science Foundation (DMR-2219046) and the Jenison Fund from Michigan State University. O.E., and the SQUID measurements were supported by the U.S. Department of Energy, Office of Science, Office of Basic Energy Sciences, Materials Sciences and Engineering Division under Grant No. DE-SC0019259. P. P. Zhang acknowledges the financial support from the U.S. Department of Energy, Office of Basic Energy Sciences, Division of Materials Sciences and Engineering under Award Number DE-SC0019120. A portion of this research used resources at the High Flux Isotope

Reactor, a DOE Office of Science User Facility operated by the Oak Ridge National Laboratory. The beam time was allocated to $WAND^2$ on proposal numbers IPTS-34588 and IPTS-37046.

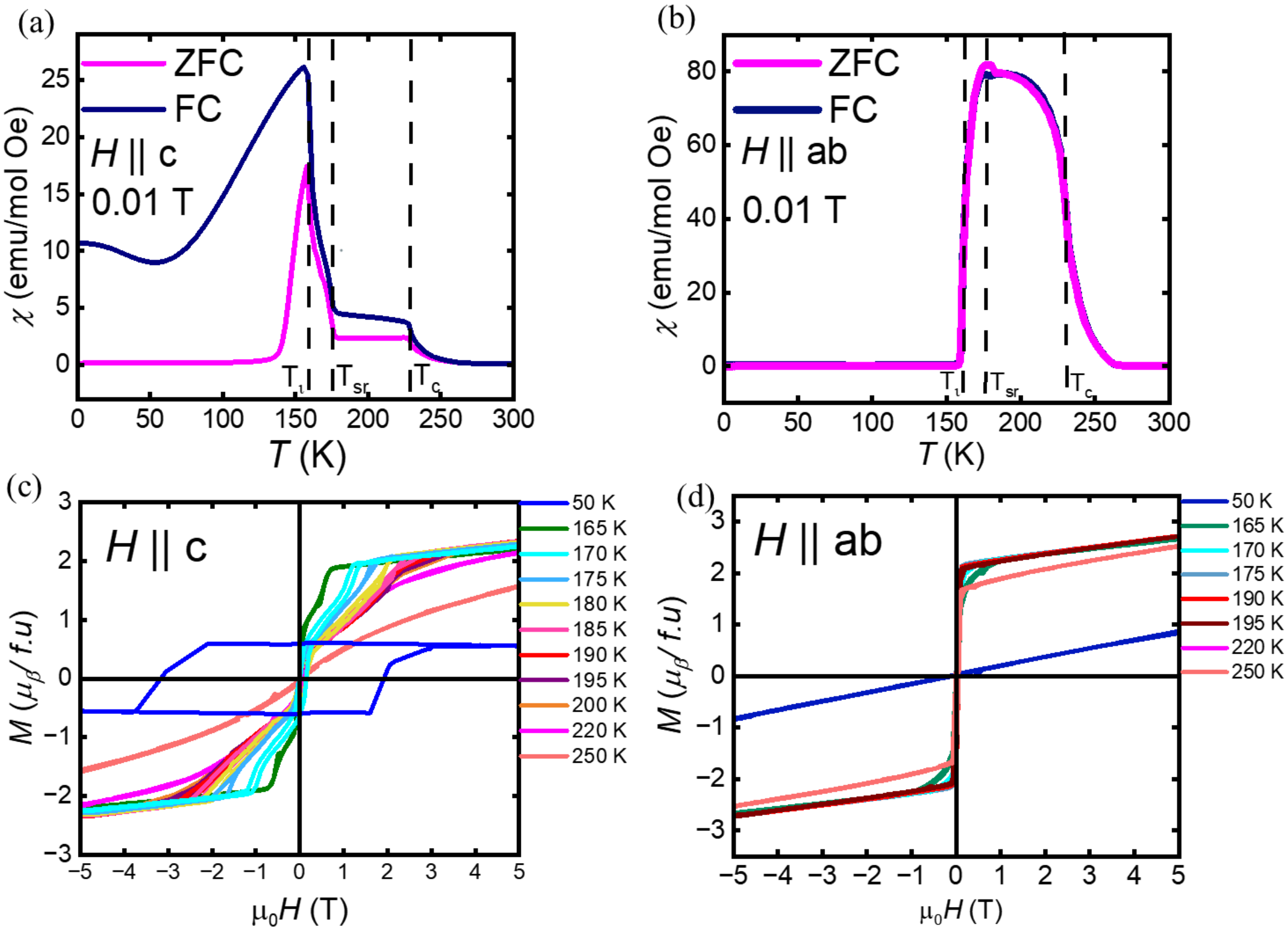

**Figure 1.** (a) Temperature dependence of magnetic susceptibility with $H \parallel c$-axis. (b) Temperature dependence of magnetic susceptibility with $H \parallel ab$-plane. The dashed lines denote the onset of magnetic anomalies. (c) Magnetic field dependence of magnetization with $H \parallel$ c measured at various temperatures. (d) Magnetic field dependence of magnetization with $H \parallel ab$ measured at various temperatures.

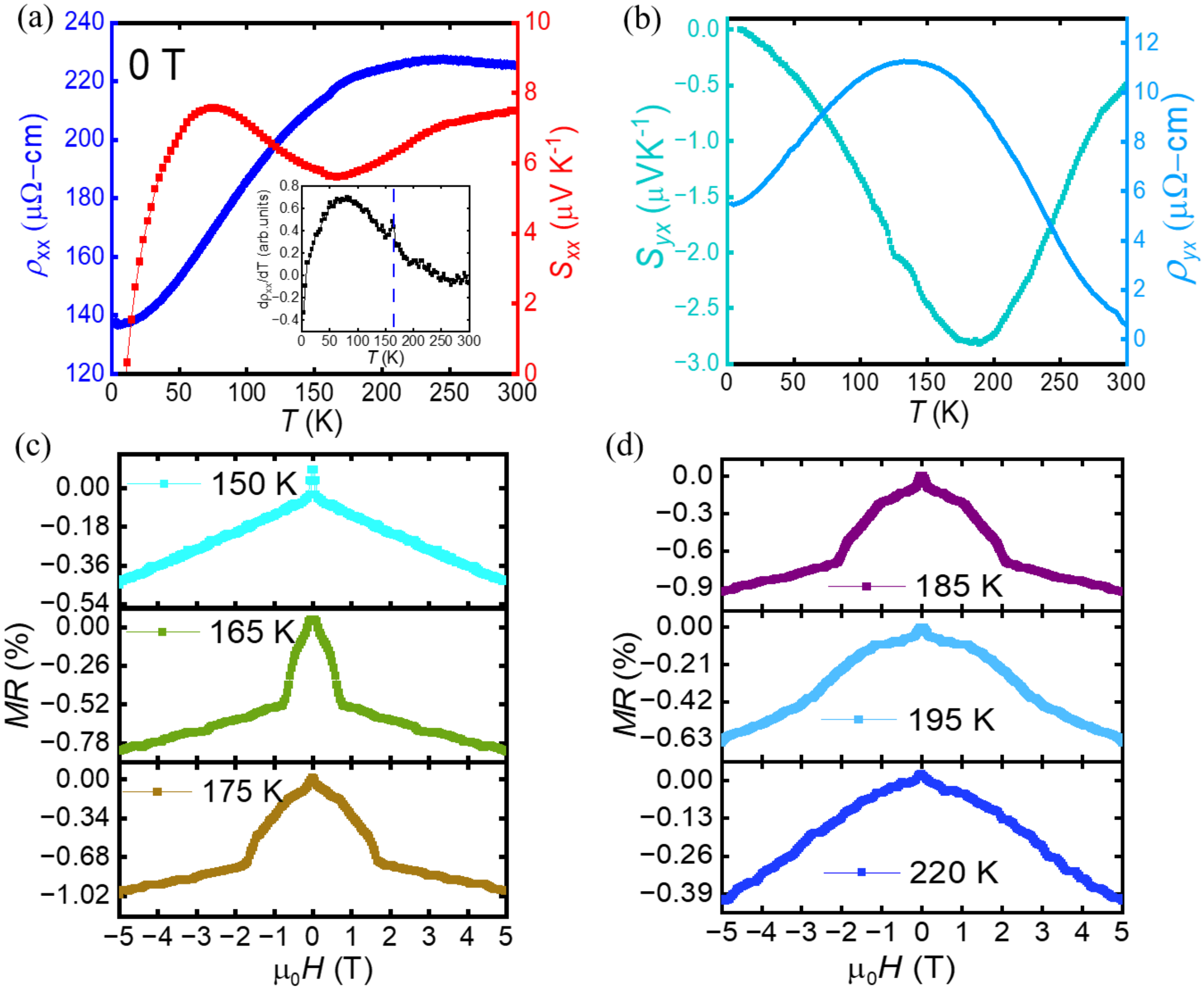

**Figure 2**. (a) Temperature dependence of resistivity ($\rho_{xx}$) and Seebeck ($S_{xx}$) measured at 0 T. (b) Temperature dependence of Hall resistivity ($\rho_{yx}$) and Nernst effect coefficient ($S_{yx}$) measured at 5 T. (c) and (d) Magnetic field dependence of magnetoresistance (MR) measured at various temperatures.

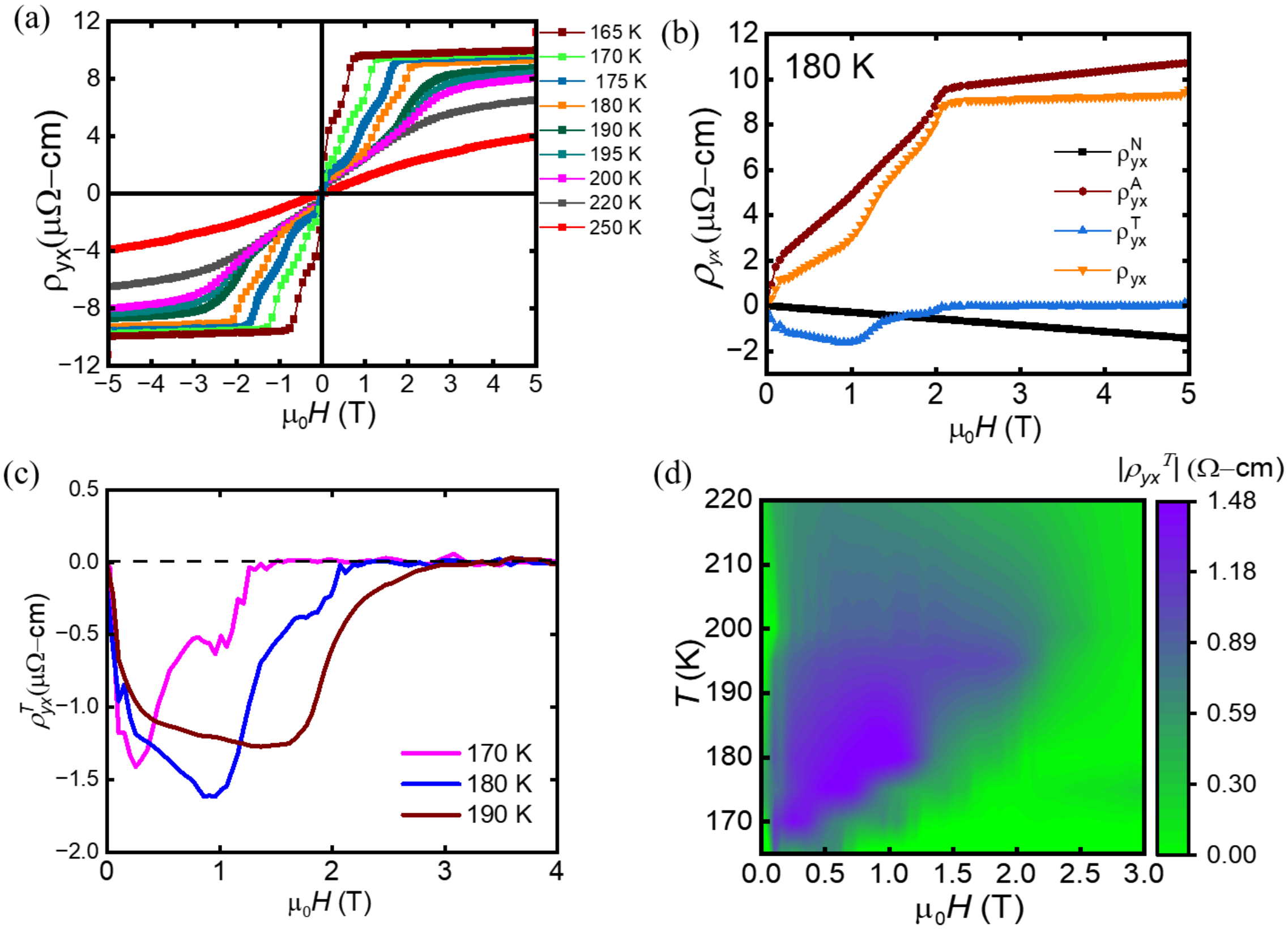

**Figure 3**. (a) Magnetic field dependence of Hall resistivity ($\rho_{yx}$) measured at different temperatures. (b) Magnetic field dependence of different Hall contributions measured at 180 K. (c) Field dependence of the extracted topological Hall resistivity at various temperatures. (d) Contour plot of topological Hall resistivity. The field was applied parallel to the *c*-axis ($H \parallel c$-axis).

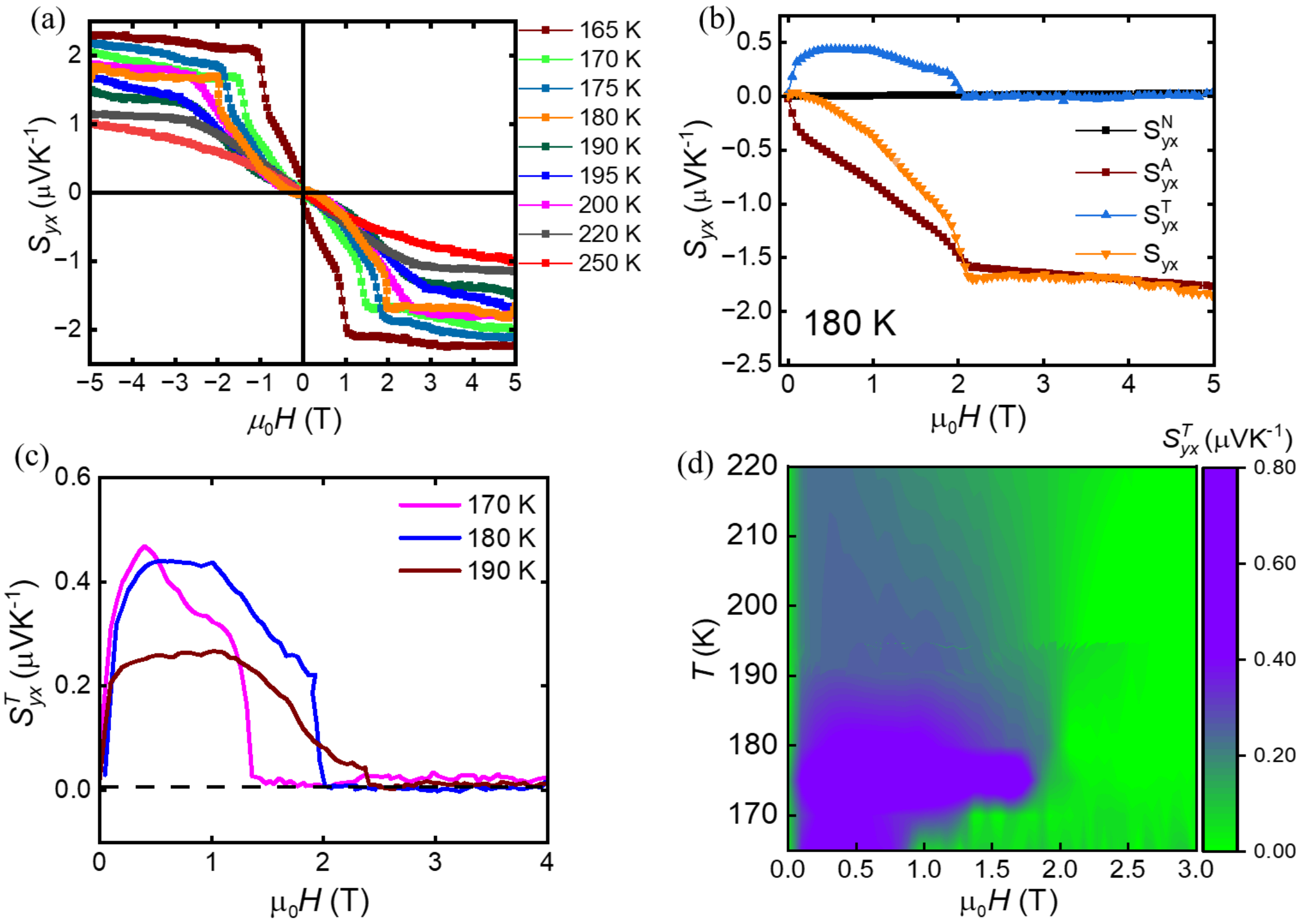

**Figure 4.** (a) Magnetic field dependence of Nernst coefficient ($S_{yx}$) measured at different temperatures. (b) Magnetic field dependence of different Nernst coefficient ($S_{yx}$) measured at 180 K. (c) Field dependence of the extracted topological Nernst coefficient at various temperatures. (d) Contour plot of topological Nernst coefficient. The field was applied parallel to the *c*-axis ($H \parallel c$-axis).

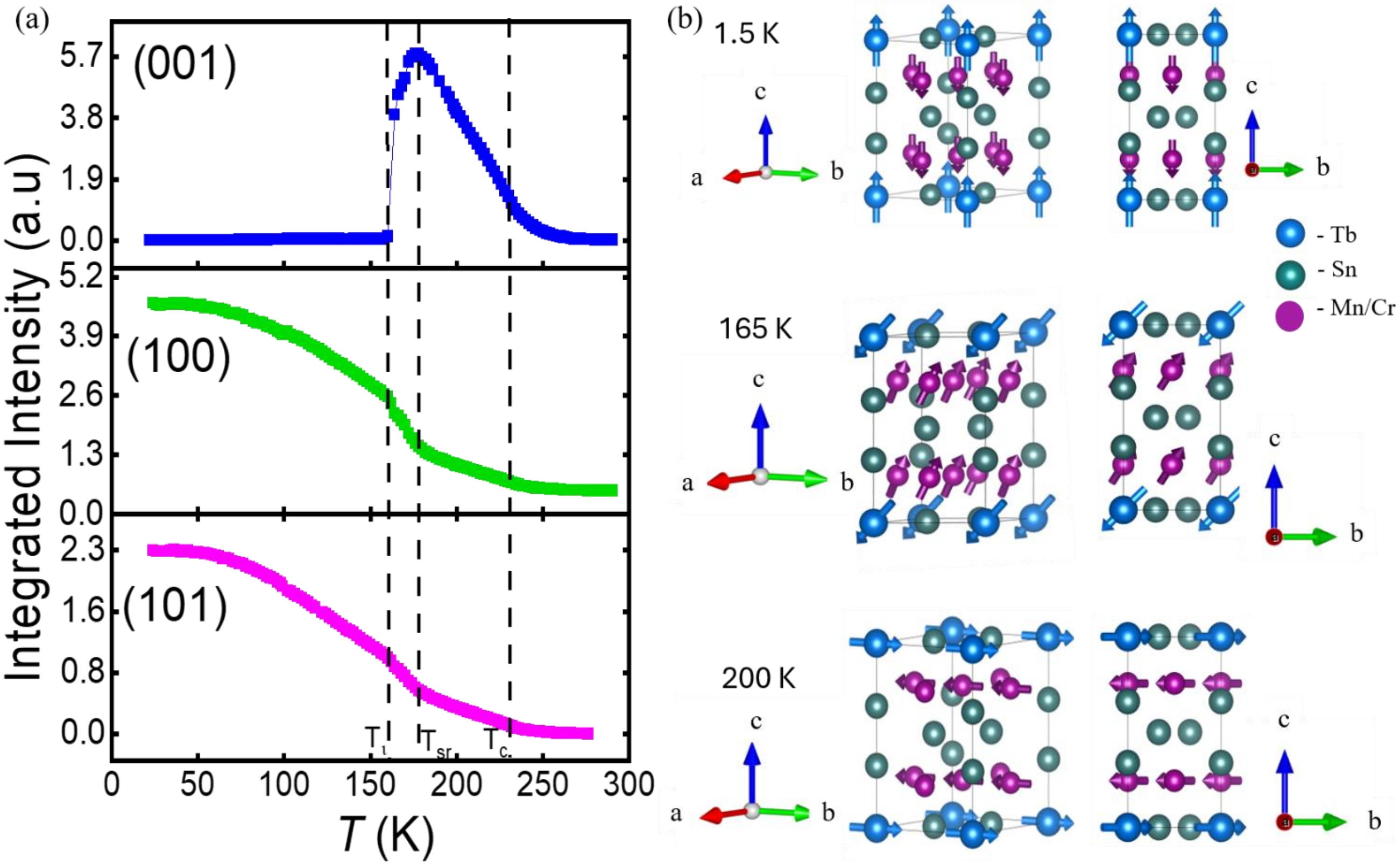

**Figure 5**. (a) Temperature dependence of various integrated intensities at zero field indicating the onset of magnetic anomalies. Top: (0 0 1), middle: (1 0 0) and bottom: (1 0 1) reflections. (b) Schematics illustrating the magnetic structure refined at 1.5 K, 165 K and 200 K.